\documentclass{article}

\usepackage{PRIMEarxiv}
\usepackage[utf8]{inputenc}
\usepackage[T1]{fontenc}
\usepackage{float}
\usepackage{hyperref}
\usepackage{url}
\usepackage{booktabs}
\usepackage{amsmath}
\usepackage{graphicx}
\usepackage{microtype}
\usepackage{xcolor}
\usepackage{colortbl}

\title{What Do Foundation Potentials Know About XANES and EXAFS?}

\author{Xiangyu Yin$^{*}$, Nina Andrejevic, Juanjuan Huang, \\
\bfseries Shelly Kelly,$^{\dagger}$ and Mathew Cherukara$^{\ddagger}$ \\
\normalfont Advanced Photon Source, Argonne National Laboratory, Lemont, IL 60439, USA\\
  * xyin@anl.gov \\
  $\dagger$ skelly@anl.gov \\
  $\ddagger$ mcherukara@anl.gov}

\hypersetup{
  hidelinks,
  pdftitle={What Do Foundation Potentials Know About XANES and EXAFS?},
  pdfauthor={Xiangyu Yin, Nina Andrejevic, Juanjuan Huang, Shelly Kelly, Mathew Cherukara},
  pdfkeywords={XANES, EXAFS, foundation interatomic potentials, X-ray absorption spectroscopy,}
}

\makeatletter
\newcommand{\eprint}[2][]{\@gobble}
\makeatother

\graphicspath{{figures/}}

\begin{document}
\pagenumbering{gobble}
\thispagestyle{empty}
\textbf{GOVERNMENT LICENSE}

The submitted manuscript has been created by UChicago Argonne, LLC, Operator of Argonne National Laboratory (“Argonne”). Argonne, a U.S. Department of Energy Office of Science laboratory, is operated under Contract No. DE-AC02-06CH11357. The U.S. Government retains for itself, and others acting on its behalf, a paid-up nonexclusive, irrevocable worldwide license in said article to reproduce, prepare derivative works, distribute copies to the public, and perform publicly and display publicly, by or on behalf of the Government. The Department of Energy will provide public access to these results of federally sponsored research in accordance with the DOE Public Access Plan. \href{http://energy.gov/downloads/doe-public-access-plan}{http://energy.gov/downloads/doe-public-access-plan}
\clearpage
\pagenumbering{arabic}
\raggedbottom
\maketitle

\begin{abstract}
Foundation interatomic potentials are becoming a unified representation of atomic structure, but what they capture remains unclear. X-ray absorption spectroscopy (XAS) can offer a direct test of what these models learn. The near-edge region (XANES) of XAS is sensitive to local chemical environment, while the extended fine structure (EXAFS) depends on precise interatomic geometry. In this study, we train one multilayer perceptron (MLP) per region to predict simulated K-edge XANES and EXAFS of eight transition metals from frozen features of three foundation potentials, neighbor distances around each absorber atom, and multiple-scattering paths. With these inputs, all MLPs outperform a graph neural network trained from scratch, reducing XANES errors by 10 to 15\% and EXAFS errors by 19 to 22\%. Ablation studies show that shell-averaged features describe local chemistry but not precise geometry, and EXAFS requires explicit distances and paths. Most of what the features add comes from the potentials' architecture rather than pretraining. Pretraining gives a 5 to 9\% gain on XANES near the absorption edge and adds little to EXAFS. Finally, we demonstrate how the trained models can be used by recovering bond and lattice distortions in a hematite example.
\end{abstract}


\section{Introduction}

Foundation interatomic potentials are becoming a unified representation of atomic structure in chemistry and materials science~\cite{riebesell2025matbench}. Models such as M3GNet, MACE, SevenNet, and UMA are trained on the energies and forces of large sets of first-principles calculations that span the periodic table~\cite{chen2022m3gnet,batatia2025macefoundation,kim2026sevennetomni,wood2025uma}. They learn a feature vector for each atom's environment that can feed downstream property models~\cite{kim2026hacknip} and captures properties the potential was never trained on, such as band gaps and magnetism~\cite{stepurko2026outoftraining}. Understanding what these features capture, and what they miss, determines how broadly a single pretrained potential can support other tasks.

One field that would gain from such a representation is X-ray absorption spectroscopy (XAS), a widely used probe of local structure~\cite{rehr2000xas}. It measures X-ray absorption by a specific element as the photon energy crosses a core-electron binding energy, such as the 1s level at the K edge. The spectrum has two regions governed by different physics. In the X-ray absorption near-edge structure (XANES), within a few tens of electronvolts of the absorption edge, the photoelectron is excited into bound and low-lying empty states and scatters multiple times among neighboring atoms. XANES is therefore sensitive to the oxidation state, coordination geometry, and bond covalency of the absorbing atom, the extent to which it shares electrons with its neighbors. In the extended X-ray absorption fine structure (EXAFS) at higher energy, most of the signal arises from single scattering, in which one neighbor scatters the photoelectron back to the absorber. A neighbor at distance $R$ contributes an oscillation with phase $2kR$ (where $k$ is the photoelectron wavenumber) plus an absorber- and neighbor-dependent phase shift, making EXAFS sensitive to the distances, geometry, and species of surrounding atoms. Multiple-scattering paths through two or more neighbors add a usually weaker, angle-dependent signal~\cite{rehr2000xas} that can become important in highly symmetric structures and near-collinear geometries due to focusing by an intermediate atom. XAS therefore tests two distinct aspects of a structural representation: the electronic structure of the absorber and the precise distances and arrangement of its neighbors.

In practice, extracting structure from a spectrum requires simulating spectra from candidate structures, for example with the multiple-scattering code FEFF~\cite{kas2020feffcode}, and comparing them with experiment. Existing databases cover many thousands of crystals~\cite{zheng2018xasdb}, and machine-learned models trained on those simulated spectra can predict a spectrum from a structure in a fraction of the time~\cite{carbone2020quantitative,rankine2022xanesnet,kharel2025omnixas,heras2026aiexafs,wang2025xastruct,lin2025cgxas}. However, many existing models are designed for one dataset, chemical system, or spectral region~\cite{timoshenko2018neural,timoshenko2019inverting}. Every new dataset, element, or spectral region thus requires training a new structural model on costly simulated spectra. Frozen features offer a way around this. OmniXAS uses frozen M3GNet features to predict the XANES of crystals~\cite{kharel2025omnixas}, and Pope et al. average MACE-MP-0 features in shells around the absorber to predict the XANES of molecular complexes~\cite{pope2026absorber}. A single pretrained potential could therefore provide the structural representation across spectroscopy tasks, leaving only a small network to be trained for each dataset.

Whether frozen features actually improve machine-learned XAS models has not been systematically investigated, and three questions remain open. The first is whether they outperform the approaches they would replace or assist, such as hand-engineered descriptors or models trained from scratch. Pope et al. compared them with a hand-built descriptor~\cite{pope2026absorber}, but did not compare against a dedicated neural network trained from scratch on the same data. Without that comparison, frozen features may be convenient without being more accurate.

The second question is whether frozen features work well for EXAFS, where they have not been tested. A potential needs interatomic distances to predict forces, so its features depend on them. However, each atom's features compress its whole environment into a fixed vector, and averaging over a shell of neighbors blurs individual neighbor positions. EXAFS is sensitive to exactly this blurring. For two neighbors of the same element separated in distance by a few tenths of an angstrom, their oscillations are in phase at low $k$ and drift out of phase as $k$ grows. Within 12~\AA$^{-1}$ (the range of our simulated spectra), their sum differs from that of two neighbors at the average distance.

The third question is where any benefit comes from. Certain network architectures can produce useful representations even with randomly initialized weights~\cite{saxe2011random,kipf2017gcn}, because architectural choices such as convolution, pooling, equivariance, and graph message passing preserve meaningful relationships without training. In interatomic potentials, these inductive biases, the assumptions built into the architecture, include passing information between neighboring atoms according to their elements and distances. A pretrained potential that predicts spectra well may therefore owe its success to its architecture rather than to what it learned from first-principles data. Without an untrained control, the two effects cannot be separated.

Here, we systematically investigate what foundation potentials capture about XANES and EXAFS. We train a multilayer perceptron (MLP) for each region to predict simulated K-edge XANES and EXAFS spectra for absorbing sites of eight transition metals (Ti to Cu) using frozen foundation-potential features together with an absorber-centered radial distribution function (RDF) and summed multiple-scattering paths (Fig.~\ref{fig:recipe}). We test three foundation potentials: SevenNet-Omni, MACE-MPA-0, and UMA-s~1.1. Randomly initialized copies of the same architectures, a graph neural network trained from scratch, and a hand-built descriptor serve as controls. We show that frozen features combined with the RDF (and, for EXAFS, the scattering paths) predict both regions more accurately than the network trained from scratch. On EXAFS, a sharp RDF with peaks a few hundredths of an angstrom wide lowers the error far more than a broader one, especially at high $k$, consistent with the EXAFS phase relation. The averaged features alone describe local chemistry but not precise geometry, so on EXAFS most of the improvement comes from the RDF and paths. Most of what the features add comes from the architecture of the potentials, whereas pretraining adds a smaller gain at the pre-edge and rising edge of the XANES and little on EXAFS. We also demonstrate structure refinement on a hematite example, where the trained model recovers known distortions of the six first-shell Fe--O bonds from either region and uniform lattice scaling from EXAFS. Finally, we evaluate transfer to 63 measured reference standards, where the model outperforms the element's average measured spectrum on XANES while measured EXAFS remains limited on chemistries absent from training.

\section{Results}

\subsection{Predicting spectra from frozen features}

\begin{figure}[t]
\centering
\includegraphics[width=\textwidth]{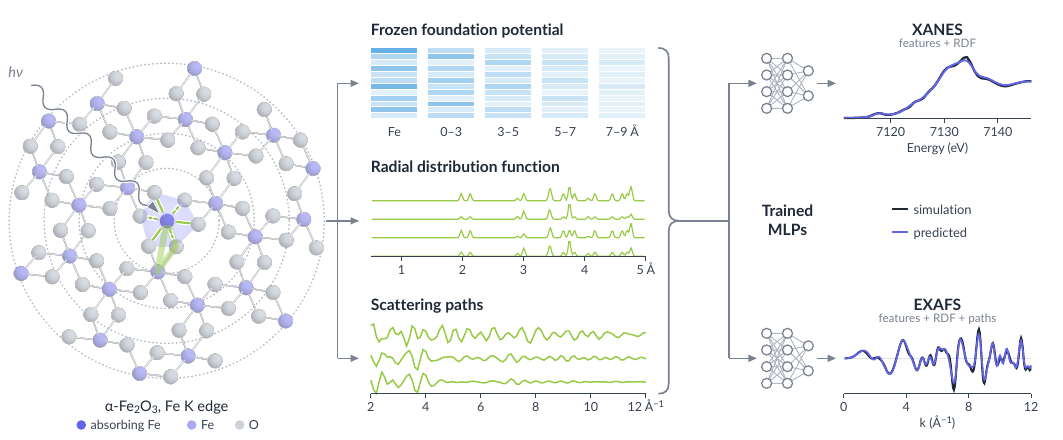}
\caption{\textbf{Predicting XANES and EXAFS from a frozen foundation potential.} Using the Fe site of hematite, $\alpha$-Fe$_2$O$_3$, as example. Left, the atoms near the absorber (the absorbing Fe in purple, other Fe light purple, O grey) over the four shells, bounded at 3, 5, 7 and 9~\AA, in which the features of neighboring atoms are averaged. The six bonds of the FeO$_6$ octahedron (shaded) are drawn by length, 1.98~\AA{} solid and 2.13~\AA{} dashed. Top, the potential, with frozen pretrained or untrained weights, gives the absorber's own features and the mean features of each shell (schematic). Middle, the radial distribution function (RDF) places a Gaussian of standard deviation 0.02~\AA{} at each neighbor distance, unweighted and weighted by the neighbor's atomic number, electronegativity and covalent radius (top to bottom, shown to 5~\AA). Bottom, the scattering paths through two neighbors (one example drawn in the structure), summed for each of three kinds of path into an oscillation in $k$ like the EXAFS (top to bottom, sine part shown). The features, the RDF and the paths are joined into one vector, from which a multilayer perceptron (MLP) for each region, the only trained part, predicts the XANES or the EXAFS $k^2\chi(k)$. For XANES, the paths enter instead as peaks at their half path length on the distance grid of the RDF (Methods). The predictions shown, from SevenNet-Omni features with the RDF for XANES and with the RDF and the paths for EXAFS, are compared with FEFF simulations.}
\label{fig:recipe}
\end{figure}

We predict the spectrum of an absorbing atom in three steps (Fig.~\ref{fig:recipe}). First, we evaluate a foundation potential on the crystal structure with frozen weights to obtain a feature vector for every atom. Because message passing exchanges information across neighbors several times, each atom's features reflect atoms several bonds away. To construct a site-level representation, we concatenate the absorber's feature vector with the mean feature vectors of surrounding atoms in four spherical shells: 0--3, 3--5, 5--7, and 7--9~\AA{} (Methods). Unlike coordination shells in EXAFS analysis, which group neighbors at a single distance, each spherical shell here can contain multiple coordination shells. These shell averages summarize the surrounding species and bonding environment that govern XANES.

Second, because averaging over shells 2 to 3~\AA{} wide blurs individual neighbor distances, we provide those distances explicitly as an absorber atom-centered radial distribution function (RDF). Every neighbor within 9~\AA{} contributes a narrow Gaussian peak at its distance, and three additional copies weight each peak by the neighbor's atomic number, electronegativity, and covalent radius to capture chemical identity (collectively referred to as the RDF in the following text). In hematite ($\alpha$-Fe$_2$O$_3$), for example, each Fe atom has six O neighbors, three at 1.98~\AA{} and three at 2.13~\AA. Gaussian peaks with a standard deviation of 0.02~\AA{} (matching the RDF grid spacing) resolve these two subshells (Fig.~\ref{fig:recipe}). Because the RDF omits interatomic angles needed for multiple scattering, we also include summed multiple-scattering paths through two neighbors, estimated solely from atomic positions and elements (Methods). These enter as oscillations in $k$ space for EXAFS and as RDF-like peaks at their half path length for XANES. While including paths further reduces EXAFS error for the pretrained features, it changes XANES error very little (Table~\ref{tab:summary}), so the XANES results shown below use the RDF without paths.

Third, the MLP maps the features, RDF, and scattering paths to the spectrum. Only the MLP is trained, with one model for XANES and one for EXAFS across all eight metals. For EXAFS, we predict $k^2\chi(k)$ so that the weaker high-$k$ oscillations carry weight. To isolate each input's contribution, we also train identical MLPs on the potential features alone, the RDF alone, and the RDF with paths.

We compare these MLPs against three baselines (Methods). The primary baseline is an absorber atom-centered message-passing graph neural network with attention pooling based on the AI-EXAFS architecture~\cite{heras2026aiexafs}. It takes an atomistic graph of the absorber atom and neighbors within 9~\AA{} and is trained end-to-end from random initialization on the simulated spectra. By contrast, the foundation potentials are evaluated on the full periodic crystal before extracting absorber-centered features, though their receptive fields remain bounded by their interaction cutoffs and message-passing depths. For each spectral region and training size, we tune the from-scratch network across multiple configurations and compare against the best validation model (Methods). The second baseline replaces the potential features with weighted atom-centered symmetry functions (wACSFs) from XANESNET~\cite{gastegger2018wacsf,rankine2022xanesnet}, averaged over the same four shells and concatenated with the same RDF. The third baseline evaluates the same foundation-potential architectures with randomly initialized, untrained weights (across three random draws) to isolate architectural effects from pretraining. For XANES, we also reproduce OmniXAS~\cite{kharel2025omnixas} on the same sites.

Our dataset consists of FEFF XANES for 68,673 absorbing sites from the OmniXAS release~\cite{kharel2024omnixasdata} together with FEFF EXAFS that we simulated for the same sites. Each site corresponds to one absorbing metal atom in a crystal, and sites for each metal are split by material into training, validation, and test sets. Every model is trained on the full training set and separately on a tenth of it, then evaluated on 6,854 test sites across 5,005 materials held out for that metal. We define the prediction error $\varepsilon$ as the summed squared difference from the simulated spectrum divided by the summed squared spectrum (0 for an exact match, 1 for a zero prediction). Because XANES is dominated by the absorption-edge step, its errors are much smaller than those of EXAFS. We therefore compare models only within each region using percentage differences in mean test error, with 95\% confidence intervals from bootstrap resampling of test materials. Reported predictions average three independent training runs (Methods).

\subsection{What frozen features know}

\begin{figure}[t]
\centering
\includegraphics[width=\textwidth]{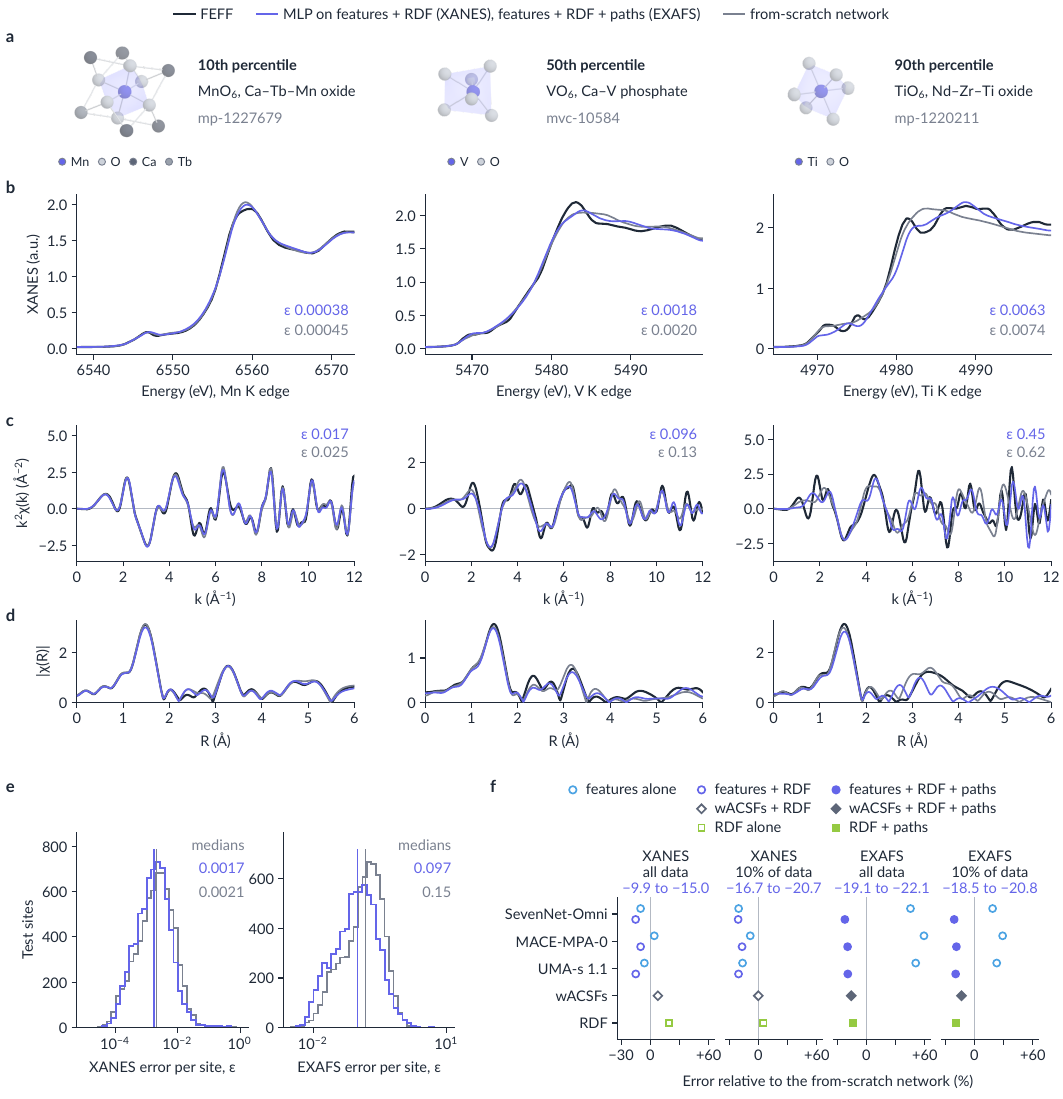}
\caption{\textbf{Accuracy across the error range.} \textbf{a}--\textbf{d}, Three test sites near the 10th, 50th and 90th error percentile in both regions for the features with the RDF (XANES) or with the RDF and the paths (EXAFS): (a) the local structure, with the absorber's coordination polyhedron and the other cations within 3.5~\AA{} colored as keyed beneath, (b) the XANES, (c) the EXAFS $k^2\chi(k)$ and (d) its Fourier transform without phase correction, with each site's error $\varepsilon$. (e) Error distributions of both models over all 6,854 test sites, with medians. In a--e, the features are SevenNet-Omni's. (f) Mean test error of each model relative to the from-scratch network, with all or a tenth of the training data. Filled markers have the paths, drawn on EXAFS only; Table~\ref{tab:summary} gives them in both regions. Numbers above the columns give the range over the three potentials for the features with the inputs of a--d, and the 95\% intervals reach at most $\pm$4.4 percentage points. }
\label{fig:predictions}
\end{figure}

\begin{table}[t]
\centering
\definecolor{tbetter}{HTML}{8384ED}\definecolor{tworse}{HTML}{DCABA4}
\caption{\textbf{What each input adds.} Mean test error relative to the from-scratch network, in percent, where negative values are lower errors. Purple marks a lower error and light red a higher one, with the shade deepening up to 30\%. Site features come from a potential or from hand-built weighted atom-centered symmetry functions (wACSFs). On XANES, where the EXAFS equation does not hold, the paths enter as peaks at their half path length (Methods). Each model averages the predictions of three training runs, and untrained entries average the errors of three draws of weights. The 95\% intervals reach at most $\pm$4.4 percentage points on XANES and $\pm$2.4 on EXAFS.}
\label{tab:summary}
\small
\begin{tabular}{llrrrr}
\toprule
 & & \multicolumn{2}{c}{XANES} & \multicolumn{2}{c}{EXAFS} \\
\cmidrule(lr){3-4}\cmidrule(lr){5-6}
Site features & Other inputs & All & A tenth & All & A tenth \\
\midrule
\multicolumn{2}{l}{From-scratch network (reference)} & 0.0 & 0.0 & 0.0 & 0.0 \\
\midrule
None & RDF & \cellcolor{tworse!65}+19.4 & \cellcolor{tworse!17}+5.2 & \cellcolor{tworse!20}+6.1 & \cellcolor{tbetter!44}$-$13.1 \\
 & RDF + paths & \cellcolor{tworse!36}+10.8 & \cellcolor{tbetter!10}$-$3.0 & \cellcolor{tbetter!45}$-$13.5 & \cellcolor{tbetter!62}$-$18.5 \\
\addlinespace[2pt]
wACSFs & RDF & \cellcolor{tworse!26}+7.8 & 0.0 & \cellcolor{tworse!7}+2.0 & \cellcolor{tbetter!31}$-$9.3 \\
 & RDF + paths & \cellcolor{tworse!18}+5.3 & \cellcolor{tbetter!4}$-$1.1 & \cellcolor{tbetter!52}$-$15.5 & \cellcolor{tbetter!44}$-$13.3 \\
\midrule
\multicolumn{6}{l}{\textit{Pretrained potentials}} \\
SevenNet-Omni & None & \cellcolor{tbetter!33}$-$9.9 & \cellcolor{tbetter!67}$-$20.2 & \cellcolor{tworse!100}+45.2 & \cellcolor{tworse!62}+18.6 \\
 & RDF & \cellcolor{tbetter!50}$-$15.0 & \cellcolor{tbetter!69}$-$20.7 & \cellcolor{tbetter!26}$-$7.8 & \cellcolor{tbetter!55}$-$16.4 \\
 & RDF + paths & \cellcolor{tbetter!51}$-$15.3 & \cellcolor{tbetter!74}$-$22.3 & \cellcolor{tbetter!74}$-$22.1 & \cellcolor{tbetter!69}$-$20.8 \\
\addlinespace[2pt]
MACE-MPA-0 & None & \cellcolor{tworse!14}+4.1 & \cellcolor{tbetter!28}$-$8.3 & \cellcolor{tworse!100}+59.1 & \cellcolor{tworse!96}+28.9 \\
 & RDF & \cellcolor{tbetter!33}$-$9.9 & \cellcolor{tbetter!56}$-$16.7 & \cellcolor{tbetter!13}$-$4.0 & \cellcolor{tbetter!49}$-$14.6 \\
 & RDF + paths & \cellcolor{tbetter!33}$-$9.8 & \cellcolor{tbetter!62}$-$18.5 & \cellcolor{tbetter!64}$-$19.3 & \cellcolor{tbetter!62}$-$18.5 \\
\addlinespace[2pt]
UMA-s~1.1 & None & \cellcolor{tbetter!20}$-$6.0 & \cellcolor{tbetter!54}$-$16.2 & \cellcolor{tworse!100}+50.6 & \cellcolor{tworse!76}+22.8 \\
 & RDF & \cellcolor{tbetter!50}$-$14.9 & \cellcolor{tbetter!68}$-$20.3 & \cellcolor{tbetter!9}$-$2.8 & \cellcolor{tbetter!52}$-$15.5 \\
 & RDF + paths & \cellcolor{tbetter!46}$-$13.7 & \cellcolor{tbetter!70}$-$21.1 & \cellcolor{tbetter!64}$-$19.1 & \cellcolor{tbetter!64}$-$19.3 \\
\midrule
\multicolumn{6}{l}{\textit{Untrained potentials}} \\
SevenNet-Omni & RDF & \cellcolor{tbetter!33}$-$9.8 & \cellcolor{tbetter!52}$-$15.7 & \cellcolor{tbetter!35}$-$10.6 & \cellcolor{tbetter!52}$-$15.7 \\
 & RDF + paths & \cellcolor{tbetter!33}$-$9.8 & \cellcolor{tbetter!56}$-$16.8 & \cellcolor{tbetter!91}$-$27.3 & \cellcolor{tbetter!65}$-$19.6 \\
\addlinespace[2pt]
MACE-MPA-0 & RDF & \cellcolor{tbetter!5}$-$1.6 & \cellcolor{tbetter!26}$-$7.8 & \cellcolor{tbetter!14}$-$4.2 & \cellcolor{tbetter!39}$-$11.6 \\
 & RDF + paths & \cellcolor{tbetter!16}$-$4.7 & \cellcolor{tbetter!39}$-$11.7 & \cellcolor{tbetter!73}$-$22.0 & \cellcolor{tbetter!55}$-$16.6 \\
\addlinespace[2pt]
UMA-s~1.1 & RDF & \cellcolor{tbetter!30}$-$9.0 & \cellcolor{tbetter!49}$-$14.7 & \cellcolor{tbetter!28}$-$8.5 & \cellcolor{tbetter!52}$-$15.6 \\
 & RDF + paths & \cellcolor{tbetter!29}$-$8.6 & \cellcolor{tbetter!54}$-$16.1 & \cellcolor{tbetter!81}$-$24.2 & \cellcolor{tbetter!65}$-$19.6 \\
\bottomrule
\end{tabular}
\end{table}

With the full training set, neither frozen features alone nor the RDF (with or without scattering paths) outperforms the from-scratch network across both spectral regions (Fig.~\ref{fig:predictions}f and Table~\ref{tab:summary}). Frozen features alone outperform the baseline on XANES for SevenNet-Omni and UMA-s~1.1, but perform 45 to 59\% worse on EXAFS. Conversely, the RDF with paths lowers EXAFS error by 14\%, whereas the RDF alone increases XANES error by 19\%. Combining both inputs outperforms the from-scratch network in both regions: adding the potential features reduces error by a further 6 to 10\% on EXAFS and 25 to 29\% on XANES. The features therefore capture local chemistry, while the RDF and paths provide precise geometry. On XANES, adding paths reduces the error of the RDF alone from 19\% to 11\% above the baseline. Once pretrained features are included, however, paths change the full-data XANES error by less than 2 percentage points across all three path forms tested with SevenNet-Omni (Supplementary Note~2 and Table~S3), and lower it by 0.8 to 1.8 percentage points with a tenth of the data. The pretrained features already capture most of what scattering paths contribute near the edge.

Figure~\ref{fig:predictions}a--d compares the from-scratch network with the SevenNet-Omni MLP (using the RDF for XANES and the RDF with paths for EXAFS) at Mn, V, and Ti test sites near the 10th, 50th, and 90th error percentiles. For the Mn and V sites, the MLP reproduces the XANES pre-edge and rising edge as well as the EXAFS oscillations and main Fourier-transform peaks. The 90th-percentile Ti site in a Nd--Zr--Ti oxide is difficult for both models, which miss part of the outer-shell signal and above-edge structure, though the MLP remains closer to FEFF. Across all test sites, the MLP error distribution shifts lower in both regions (Fig.~\ref{fig:predictions}e), achieving lower error on 60\% of sites for XANES and 80\% for EXAFS (Supplementary Note~1).

Combined with the RDF, frozen features from every foundation potential outperform the from-scratch network (Fig.~\ref{fig:predictions}f, purple), reducing mean error by 10 to 15\% on XANES and (with scattering paths) by 19 to 22\% on EXAFS. When trained on only a tenth of the data, the advantage on XANES widens to 17 to 21\%, while the EXAFS gain holds at 19 to 21\%. On XANES, SevenNet-Omni features with the RDF also achieve 8\% lower error than our reproduction of OmniXAS in its strongest configuration.

The foundation-potential features also outperform hand-built wACSFs. Paired with the same RDF, wACSFs do not improve over the from-scratch network on XANES (Fig.~\ref{fig:predictions}f, diamonds). Given identical geometric inputs, the potential features reduce error relative to wACSFs by 16 to 21\% on XANES and 4 to 9\% on EXAFS at both training sizes (Table~\ref{tab:summary}).

\subsection{EXAFS needs finely resolved distances and scattering paths}
\label{sec:exafs}

\begin{figure}[t]
\centering
\includegraphics[width=\textwidth]{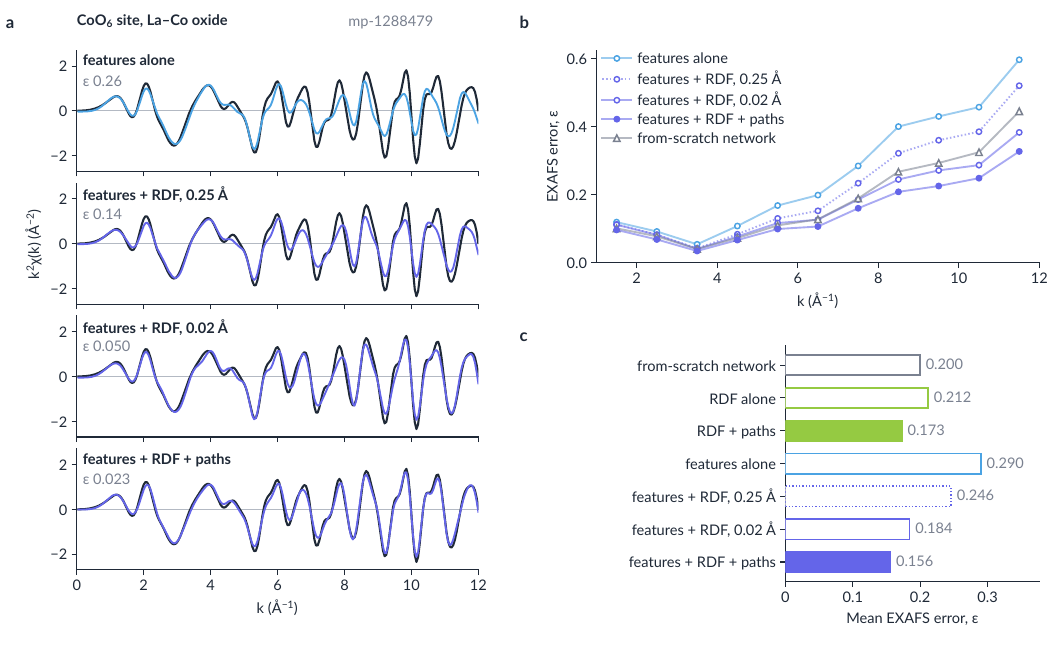}
\caption{\textbf{EXAFS needs finely resolved neighbor distances and the scattering paths.} \textbf{a}, EXAFS of a Co site in a La--Co oxide (Materials Project entry mp-1288479) against FEFF (black), predicted from SevenNet-Omni features alone, features + RDF with Gaussians of standard deviation 0.25~\AA{} (broad) or 0.02~\AA{} (sharp), and features + sharp RDF + paths. Values are the site's error $\varepsilon$. \textbf{b}, Error at each wavenumber over all 6,854 test sites, in windows 1~\AA$^{-1}$ wide, for the models of a and the from-scratch network. \textbf{c}, Mean EXAFS test error of the models of b and of the sharp RDF alone and with the paths. Filled markers and bars have the paths. }
\label{fig:exafs}
\end{figure}

The phase of EXAFS oscillations suggests why potential features alone fall short on EXAFS despite performing well on XANES. Oscillations from two neighbors separated in distance by $\delta R$ drift apart in phase by $2k\,\delta R$ as $k$ increases. For $\delta R$ of 0.25~\AA{}, this phase difference reaches 6 radians (nearly a full period) at 12~\AA$^{-1}$, whereas for 0.02~\AA{} it stays near half a radian. If distance blurring is the cause, adding the RDF should help most at high $k$ and only when its peaks are narrow.

Figure~\ref{fig:exafs}a illustrates this behavior at a Co site in a La--Co oxide from the test set. Using potential features alone, the predicted EXAFS follows the simulated oscillations up to about 6~\AA$^{-1}$ before losing amplitude and phase accuracy. Adding a broad RDF (0.25~\AA{} peak width) recovers part of the signal, whereas the sharp RDF (0.02~\AA{} width) tracks the oscillations out to 12~\AA$^{-1}$, and adding scattering paths improves agreement further.

The same trend holds across all test sites (Fig.~\ref{fig:exafs}b). Without paths, the sharp RDF lowers the error of features alone by only 6\% between 1 and 2~\AA$^{-1}$, but by 35 to 39\% above 6~\AA$^{-1}$, consistent with the phase argument. Combining features with the sharp RDF and paths outperforms the from-scratch network at every $k$ above 1~\AA$^{-1}$. Fine distance resolution is important: without paths, the sharp RDF reduces EXAFS error by 25\% compared with the broad RDF (Fig.~\ref{fig:exafs}c).

Averaging potential features over 18 narrower shells instead of four did not reduce EXAFS error, indicating that finer shell binning does not substitute for the sharp RDF. Because our simulated spectra omit thermal vibrations (Methods), we also tested applying uniform Debye--Waller damping (with factors $\sigma^2$ of 0.005 and 0.01~\AA$^2$) to both simulated and predicted spectra, which attenuates the high-$k$ oscillations where peak width matters most. Under this damping, the advantage of the sharp RDF over the broad RDF narrows from 25\% to 18\% and 12\%, respectively. With scattering paths included, the potential features still maintain an error at least 14\% below the from-scratch network.

Including multiple-scattering paths, which encode angular geometry between neighbors, reduces EXAFS error for each potential with the sharp RDF by an additional 16 to 17\% on the full training set and about 5\% on a tenth of the data. This improvement appears across all wavenumbers (Fig.~\ref{fig:exafs}b) and all eight metals. Models using the RDF alone, wACSFs, or untrained potentials benefit similarly from adding paths on EXAFS (Table~\ref{tab:summary}).

\subsection{What pretraining adds}

\begin{figure}[t]
\centering
\includegraphics[width=\textwidth]{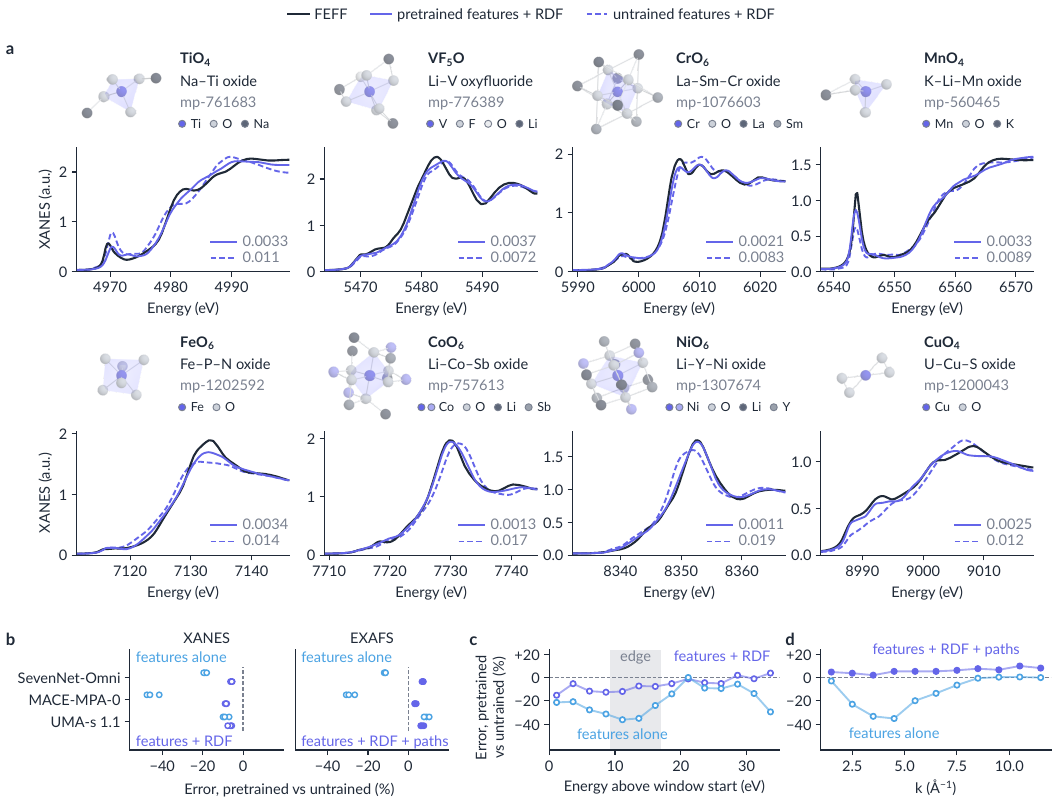}
\caption{\textbf{What pretraining adds.} \textbf{a}, XANES of one test site per metal, from Ti to Cu, each a site where all three potentials gain from pretraining, with its local structure: the absorber's coordination polyhedron and the other cations within 3.5~\AA{}, colored as keyed beside it, with the material and its Materials Project entry. Values are each site's error $\varepsilon$, with pretrained (solid) and untrained (dashed, the first of three draws) SevenNet-Omni weights. \textbf{b}, Mean test error with pretrained relative to untrained weights for each potential, for features alone (light blue) and with the RDF (purple, filled on EXAFS, where the paths are added), one point for each of three draws of untrained weights. \textbf{c},\textbf{d}, The same relative error for SevenNet-Omni over all test sites, as one curve for features alone and one with the RDF (c) or the RDF and the paths (d), at each energy of the XANES window (c, windows 2.5~eV wide, with a grey band over the energy range that holds the rising edge of 80\% of test spectra) and each wavenumber of the EXAFS (d, windows 1~\AA$^{-1}$ wide), with one draw of untrained weights. Below zero, pretraining lowers the error, and the dashed line at zero marks equal error with and without pretraining.}
\label{fig:pretraining}
\end{figure}

To separate the effect of pretraining from architecture, we repeated every comparison using randomly initialized copies of the same potentials across three weight draws (Fig.~\ref{fig:pretraining}b). For features alone, pretraining clearly helps, reducing XANES error by 7 to 48\% across the three potentials and lowering EXAFS error for SevenNet-Omni and MACE-MPA-0. Once geometric inputs are included (the RDF for XANES, and the RDF with paths for EXAFS), this advantage narrows or reverses. On EXAFS with the full training set, pretrained features yield 3 to 8\% higher error than untrained ones (Fig.~\ref{fig:pretraining}b, filled points), and range from 2.3\% lower to 0.3\% higher with a tenth of the data (Table~\ref{tab:summary}). On full-data XANES, pretrained features retain a 5 to 9\% advantage across all three potentials (5 to 8\% with paths; all 95\% confidence intervals lie between 3 and 11\%). Even so, with the full training set, untrained features still improve over the geometric inputs alone in both regions for every potential and random draw. Most of the gain from potential features beyond geometry therefore comes from the architecture rather than pretraining.

Examining where pretraining reduces error across each spectrum clarifies what it captures. For each metal, Fig.~\ref{fig:pretraining}a shows a test site where pretraining lowers XANES error across all three potentials. At these sites, untrained weights shift or distort the pre-edge, rising edge, or main peak, whereas pretrained weights remain closer to FEFF. Across all test sites, the benefit is largest within the first 20~eV (spanning the pre-edge and rising edge) and drops to a few percent above the main peak (Fig.~\ref{fig:pretraining}c); UMA-s~1.1 shows the same behavior. This pattern aligns with the strong sensitivity of the pre-edge and rising edge to oxidation state, coordination geometry, and bond covalency~\cite{wong1984vanadium,degroot2009preedge}. EXAFS shows the opposite trend for SevenNet-Omni (Fig.~\ref{fig:pretraining}d). With features alone, pretraining helps between 2 and 7~\AA$^{-1}$, where coarse structural information suffices. Once the RDF and paths are included, however, untrained weights outperform pretrained weights at every $k$ above 1~\AA$^{-1}$, most notably at high $k$.

Two factors in our evaluation could bias the measured pretraining gain. First, the pretraining sets of SevenNet-Omni and MACE-MPA-0 include structures from nearly all of our test materials~\cite{deng2023chgnet}. Because this overlap can only favor pretrained weights, the modest gain we measure is likely an upper bound. Second, the potentials are trained on density-functional theory (DFT) calculations, whereas FEFF uses multiple-scattering theory, raising the question of whether pretraining helps more on DFT-simulated spectra. We tested this on 4,244 Ti and Cu sites with XANES simulated in VASP as well as FEFF (Methods). With the RDF, pretrained features outperform untrained features on these two metals by 10 to 11\% on FEFF spectra and by 14\% on VASP spectra, showing a comparable gain under both simulation methods.

\subsection{Using the model to refine structures}

\begin{figure}[t]
\centering
\includegraphics[width=\textwidth]{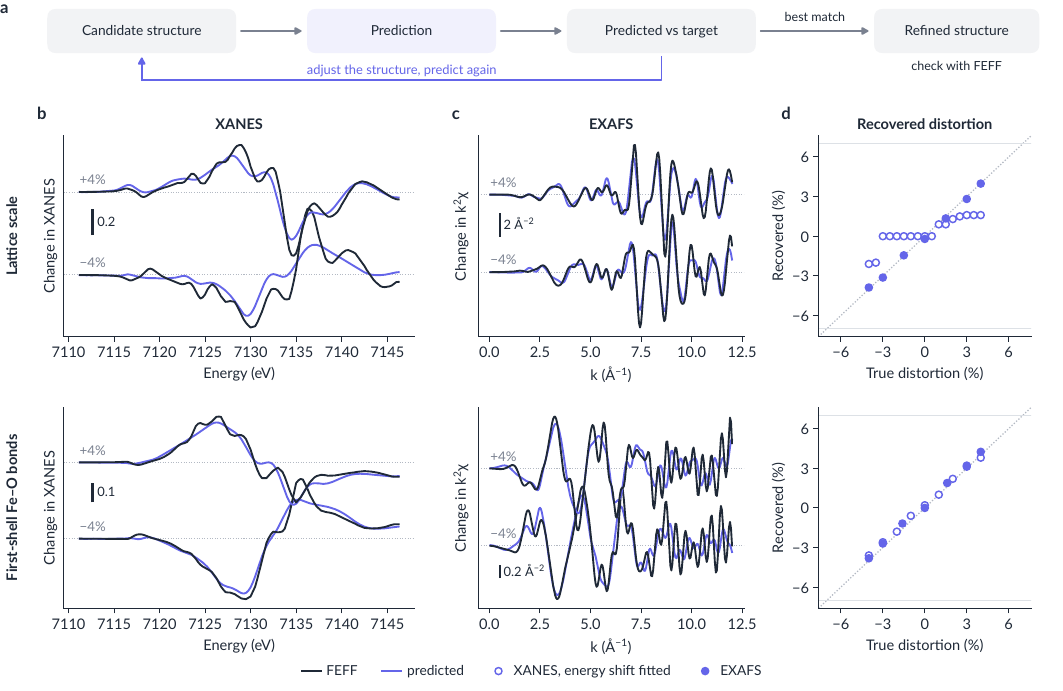}
\caption{\textbf{Refining a structure with predicted spectra.} \textbf{a}, The refinement loop: the spectrum of a candidate structure is predicted, the structure is adjusted until the prediction best matches the target, and FEFF can then check the refined structure. \textbf{b},\textbf{c}, Change of the XANES (b) and the EXAFS $k^2\chi(k)$ (c) of hematite when its lattice (top) or its six Fe--O bonds (bottom) are scaled by $-4$ and $+4\%$, from FEFF (black) and predicted from SevenNet-Omni features with the RDF, and in c also the paths (purple), offset, with dotted lines at zero change and bars giving the scale (XANES in arbitrary units). \textbf{d}, Distortion recovered by searching the predictions for the best match to each FEFF target, against the true distortion, from the XANES with an energy shift fitted (open circles) and from the EXAFS (filled circles). The dotted diagonal marks exact recovery, and grey lines the ends of the search.}
\label{fig:refinement}
\end{figure}

A primary intended application of these surrogate models is refining atomic structures against measured spectra (Fig.~\ref{fig:refinement}a). In an iterative refinement loop, the model predicts the spectrum of a candidate structure, compares it with experiment, and updates the structure until the match converges, with a final FEFF calculation validating the refined model. Similar loops have long been used in standard XANES and EXAFS data analysis using either direct multiple-scattering calculations~\cite{benfatto2001mxan,newville2013larch} or compound-specific surrogates ranging from interpolation~\cite{smolentsev2006fitit} to neural networks~\cite{martini2020pyfitit,zhan2025gnnxanes} fitted to precomputed spectra. Here, the model is trained once and remains fixed inside the loop, enabling evaluation of many candidate structures for a new sample without retraining or running FEFF at each step. For refinement to succeed, however, predicted spectra must respond to structural perturbations in the same way as FEFF, a property not guaranteed by low static test error alone.

We test and demonstrate this capability on a hematite example (whose Fe site is absent from training) using FEFF spectra of known distorted structures as targets. We apply two distortions, each by up to 4\% in either direction: uniform lattice scaling and radial displacement of the six O neighbors along the Fe--O bonds. For each target, a grid search evaluates candidate distortions from $-7$ to $+7\%$ and selects the structure minimizing the error $\varepsilon$ against the target. Because experimental XANES must also be aligned in energy, the XANES search jointly fits an energy shift alongside the structural parameter. We consider a distortion recovered when the retrieved values track the true values monotonically with a median error within one percentage point.

The predicted spectral differences closely follow FEFF (Fig.~\ref{fig:refinement}b,c), matching the shape and a median 79 to 97\% of the amplitude across targets. The grid search recovers local Fe--O bond distortions from either XANES or EXAFS, and uniform lattice scaling from EXAFS, with median errors below 0.3 percentage points (Fig.~\ref{fig:refinement}d). Lattice scaling is harder to recover from XANES because uniform expansion shifts spectral features in energy similarly to an overall energy offset, allowing the fitted energy shift to absorb much of the distortion (Fig.~\ref{fig:refinement}d, top, open circles). Displacing only the six O neighbors alters the XANES shape rather than simply shifting its energy, whereas EXAFS resolves both distortions directly through the $2kR$ phase dependence of each neighbor. In this example, the surrogate replaces FEFF inside the search, with EXAFS suited for lattice scaling and either region suited for local bond distortions. Applying such refinement to real experiments also requires transfer from simulated to measured spectra, which we evaluate next.

\subsection{Transfer to measured spectra}

\begin{figure}[t]
\centering
\includegraphics[width=\textwidth]{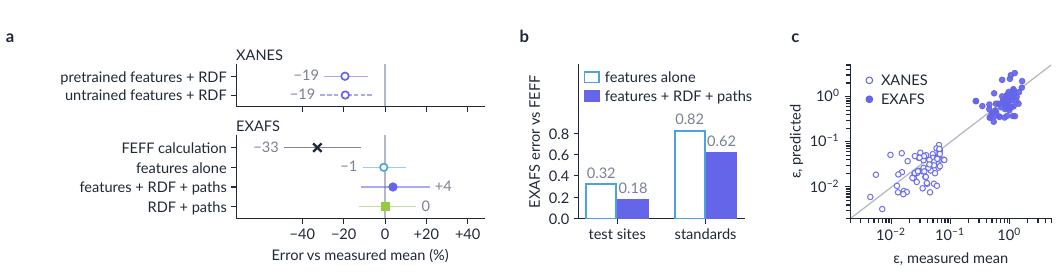}
\caption{\textbf{From simulated to measured spectra.} The 63 measured standards of Ti, Fe, Co, Ni and Cu whose materials are absent from training. Each prediction is calibrated to the measured spectrum with parameters fitted on the same element's other standards. \textbf{a}, Error of each prediction relative to the measured mean, the average measured spectrum of the element's other standards. For XANES, SevenNet-Omni features with the RDF, with pretrained and with untrained weights (dashed). For EXAFS, FEFF calculated on each standard's structure (cross) and MLPs on SevenNet-Omni features alone, on features + RDF + paths and on RDF + paths (square), filled where they have the paths. Bars are 95\% intervals over resampled standards. \textbf{b}, Mean EXAFS error against FEFF over sites, on the test sites of the same five metals and on the standards' own structures, of the MLP on the features alone (open) and on features + RDF + paths (filled). \textbf{c}, Each standard's error against that of the measured mean for pretrained SevenNet-Omni features, with the RDF for XANES (open circles) and with the RDF and the paths for EXAFS (filled circles). }
\label{fig:measured}
\end{figure}

To evaluate transfer to experiment, we compared model predictions against measured K-edge spectra of 63 unseen reference standards spanning Ti, Fe, Co, Ni, and Cu~\cite{ishii2023integration}. Because simulated and measured spectra differ in energy alignment, broadening, and amplitude, each prediction is calibrated using a few parameters fitted on the remaining standards of the same element (Methods). As a structure-agnostic baseline, we compare against the \emph{measured mean}, defined as the average measured spectrum of the element's other standards.

On measured XANES, the SevenNet-Omni MLP with the RDF achieves 19\% lower error than the measured mean and beats this baseline on two-thirds of the standards (Fig.~\ref{fig:measured}a,c). Despite being trained exclusively on simulated spectra, the model captures some structure-specific variations beyond the elemental average once simple calibration parameters account for systematic simulation-to-experiment offsets. Untrained weights perform comparably (Fig.~\ref{fig:measured}a), indicating that the modest pretraining gain seen on simulated XANES cannot be resolved across 63 standards.

Transfer to measured EXAFS is more challenging. Direct FEFF simulations of each standard's structure reduce error by 33\% relative to the measured mean, whereas none of the three MLPs improves measurably over that baseline (Fig.~\ref{fig:measured}a). Against FEFF itself, the SevenNet-Omni MLP (with RDF and paths) incurs an error of 0.62 on the standards, compared with 0.18 on test sites of the same five metals (Fig.~\ref{fig:measured}b). This drop likely stems from out-of-distribution chemistry: every training site contains oxygen, whereas 37 of the 63 standards are oxygen-free. On the 26 oxygen-containing standards, the MLP error exceeds FEFF's by only 13\%, versus 80\% on the oxygen-free standards. A similar gap appears within the simulated test set, where 30\% of sites with unseen element combinations fall in the worst-predicted tenth for EXAFS, compared with 1\% of sites whose element combinations appear in over 100 training materials.

\section{Discussion}

We have shown that shell-averaged frozen features from foundation potentials capture the local chemistry of an absorbing site but not its fine geometry. Paired with an absorber-centered RDF and (for EXAFS) multiple-scattering paths, a small MLP per region predicts both XANES and EXAFS more accurately than a graph neural network trained from scratch on the same data. Our controls trace this performance to three sources: the message-passing architecture of the potentials, a smaller pretraining gain concentrated at the XANES pre-edge and rising edge, and explicit geometric inputs that provide the fine distance resolution required by EXAFS.

The dominance of architecture over pretraining is physically consistent with how message-passing potentials operate. Even with random weights, each interaction layer aggregates neighboring elements and distances so that distinct local environments map to distinct feature vectors, similar to random-feature behavior observed in other neural architectures~\cite{saxe2011random,kipf2017gcn}, providing a rich basis for the MLP. Pretraining reshapes these features to predict energies and forces, which likely helps most where spectroscopy shares the same underlying physics: oxidation state and bond covalency govern both total energies and the XANES pre-edge and rising edge. Conversely, EXAFS oscillations far above the edge are governed primarily by neighbor distances, geometry, and species. Once the RDF and scattering paths supply this geometry directly, tuning features toward energies and forces offers little additional benefit and slightly degrades full-data EXAFS accuracy (Fig.~\ref{fig:pretraining}b).

EXAFS also exposes what shell-averaged potential features omit. Although an interatomic potential must resolve distances accurately to predict forces, its shell-averaged features do not preserve individual neighbor distances to a few hundredths of an angstrom, and binning into 18 narrower shells did not recover that precision. We note that our experiments do not distinguish whether this information is absent from the per-atom representations or lost during shell averaging. Appending the sharp RDF and multiple-scattering paths closes this gap at little computational cost, mirroring conventional EXAFS analysis based on explicit scattering paths. We thus suggest that any learned structural representation intended for EXAFS be tested directly for high-$k$ distance resolution.

These findings offer practical guidance for building spectroscopy surrogates. A frozen foundation potential can replace a task-specific graph network trained from scratch, a single MLP per region can generalize across all eight transition metals, and explicit RDF and path inputs should be included for EXAFS. In the low-data regime, the advantage of frozen features widens on XANES and holds on EXAFS, making this approach well suited to costly high-fidelity spectral datasets. Pretrained weights remain preferable for XANES, where every potential gains modestly, whereas untrained architectures perform slightly better on full-data EXAFS once geometric inputs are present. Any claim that pretraining benefits a spectroscopic task should therefore include an untrained architectural control. Similarly, models intended for structure refinement must be evaluated on spectral changes with respect to structural perturbations, not static test error alone. We also note that while Pope et al. found MACE-MP-0 features and wACSFs comparable on molecular XANES~\cite{pope2026absorber}, foundation-potential features consistently outperform wACSFs on crystals across both regions when given identical geometric inputs.

Bridging the remaining gap to experiment requires addressing both chemical coverage and simulation fidelity. On measured XANES, our calibrated predictions already outperform the measured mean, but models trained on FEFF XANES inherit FEFF's known approximations near the absorption edge relative to experiment~\cite{rehr2000xas}. On measured EXAFS, direct FEFF simulations beat the measured mean by 33\%, whereas our MLPs do not yet match FEFF, especially on oxygen-free chemistries absent from training. Expanding training datasets to cover non-oxide chemistries, thermal and static disorder, and higher-fidelity DFT or Bethe--Salpeter XANES calculations \cite{cao2026tikedge} (as tested here on VASP XANES) is the direct path forward. Because the foundation potential remains frozen, adapting to each new spectral dataset requires training only a lightweight MLP.

\section{Methods}

\subsection{Spectra and splits}

The sites are the K-edge absorbing sites of the eight metals from Ti to Cu in the Materials Project structures~\cite{jain2013materialsproject} from the OmniXAS release~\cite{kharel2025omnixas,kharel2024omnixasdata}, 68,673 in all. The XANES are the FEFF9~\cite{rehr2010feff9} spectra simulated and released by the OmniXAS authors, on 141 points spaced 0.25~eV over a 35~eV window that begins below the edge and is too short for normalization to the edge step. The spectra therefore keep FEFF's own absorption scale, and we show simulated XANES in arbitrary units. For EXAFS, we simulated $k^2\chi(k)$ of every site on 240 points spaced 0.05~\AA$^{-1}$ from 0.05 to 12~\AA$^{-1}$ with FEFF10~\cite{kas2021feff10,kas2022core}, from the input that pymatgen~\cite{ong2013pymatgen} writes, with the amplitude reduction factors from AI-EXAFS~\cite{heras2026aiexafs} and non-self-consistent scattering potentials. Both sets of calculations use the static crystal structure without thermal vibration, and the EXAFS path sum has no Debye--Waller factor ($\sigma^2 = 0$ for every path). We set $\sigma^2$ to zero because it depends on the temperature and on the vibrations of each material, which the structures do not carry, and a damping can be applied to a predicted spectrum afterwards. Supplementary Note~4 damps simulated and predicted EXAFS alike by $\exp(-2\sigma^2k^2)$, the same for every path, with $\sigma^2$ up to 0.01~\AA$^2$. The undamped spectrum is the harder target, because damping weakens the oscillations at high $k$, where an error in a distance shifts the phase most. At 0.01~\AA$^2$, damping roughly halves the error of every model in Supplementary Note~4, from 0.156 to 0.088 for SevenNet-Omni features with the RDF and the paths, and from 0.200 to 0.103 for the from-scratch network. Self-consistency mainly shifts the edge energy, which EXAFS analysis always treats as a free parameter, and the ranking of the models holds on 421 sites recalculated with self-consistent potentials (Supplementary Note~1). We used the released split of each metal, in which no material appears in more than one part, and a reduced training set with the sites of a tenth of each metal's training materials. Because a material can hold sites of several metals, 1,603 of the 6,854 test sites share a material with training or validation sites of another metal, and the ranking of the models holds without them (Supplementary Note~1). The VASP~\cite{kresse1996vasp} XANES of Ti and Cu are from the same OmniXAS release~\cite{kharel2024omnixasdata}.

\subsection{Features and radial distribution function}

SevenNet-Omni~\cite{kim2026sevennetomni}, MACE-MPA-0~\cite{batatia2025macefoundation} and UMA-s~1.1~\cite{wood2025uma} were evaluated on each periodic structure with frozen weights. For each atom, we took the scalar outputs and the lengths (norms) of the equivariant features of every interaction layer. A site is described by the absorber's own features, the means of the features of the atoms in four spherical shells around it, from 0 to 3, 3 to 5, 5 to 7 and 7 to 9~\AA, and the number of atoms in each shell, standardized on the training sites and reduced to 256 principal components. The absorber itself is left out of the shell means, while its periodic images enter the shell they fall in. The RDF is a histogram of the distances from the absorber to every other atom of the 9~\AA{} cluster in which each distance adds a Gaussian of unit height and standard deviation 0.02~\AA, sampled from 0.5 to 9~\AA{} in steps of 0.02~\AA, so that the height of an isolated peak approximately counts the atoms at that distance. It is computed four times, unweighted and weighted by the neighbor's atomic number, Pauling electronegativity or covalent radius, and every model with the RDF uses all four. They are standardized together with the absorber's own atomic number, electronegativity and covalent radius and appended to the feature components. The broad RDF of the control uses Gaussians of standard deviation 0.25~\AA{} on the same grid and was used for EXAFS only. The untrained controls use each potential's architecture with weights from its own random initialization, at three seeds, processed exactly like the pretrained features.

\subsection{Scattering paths}

The RDF records how far each neighbor is from the absorber but not the angles between neighbors, on which multiple scattering depends. We therefore also give the multiple-scattering paths through two neighbors $i$ and $j$ of the absorber $0$, of three kinds: the triangle $0\to i\to j\to 0$, the path $0\to i\to j\to i\to 0$, which visits $i$ twice, and the path $0\to i\to 0\to j\to 0$. The amplitude $A(k)$ of a path falls off with the length of each leg and depends, at each atom the path scatters from, on the element of that atom and the angle through which the photoelectron is scattered. We estimate it from the positions and elements of the atoms alone, so no FEFF quantities enter (Supplementary Note~2). For EXAFS, each path with a half path length $R_\mathrm{eff}$ up to 8.5~\AA{} adds $kA(k)\sin(2kR_\mathrm{eff})$ and $kA(k)\cos(2kR_\mathrm{eff})$ to the sums for its kind. The first is the path's term in the standard EXAFS equation, $A(k)\sin(2kR_\mathrm{eff})/k$, without its phase shift and multiplied by $k^2$ like the target, and the second lets the MLP shift the phase of the summed signal. The EXAFS equation does not hold in the 35~eV XANES window, where $k$ reaches only about 3~\AA$^{-1}$, so for XANES each path with a half path length up to 6~\AA{} instead adds a peak at that distance, weighted by its amplitude, on the distance grid of the RDF. In both regions, paths much weaker than the site's strongest single-scattering path are left out, and the sums are standardized and appended after the RDF. For EXAFS, we chose the range and the three kinds of path by breaking the FEFF spectra of test sites into their scattering paths. A repeat on validation sites supports the same choice, and the paths still lower the EXAFS error on the test sites outside the materials of that breakdown. For XANES, the range and kinds were chosen on validation sites (Supplementary Note~2).

\subsection{Training}

The MLP has three hidden layers and predicts the spectrum scaled per absorbing metal. It was trained with the Adam optimizer~\cite{kingma2015adam} on the square root of the relative squared error over each batch, with early stopping on validation sites, and the predictions of three training seeds were averaged. For EXAFS, we trained every MLP from one random start with each of four settings of learning rate and dropout, and trained the setting with the lowest validation error from two more starts (Supplementary Note~2). The second and third draws of untrained weights reuse the setting chosen for the first. Averaging the three training runs lowers the error more for the models with the paths, so with all training data the paths lower the EXAFS error by 15.5 to 16.7\% for averaged models and by 7.5 to 10.5\% between single models. Two choices were settled with preliminary experiments before the comparisons presented above: updating the weights of SevenNet-Omni or MACE-MP-0, an earlier MACE foundation potential, on the VASP XANES of Ti and Cu never beat the frozen features by more than 3\%, and one MLP trained on all eight metals lowered the error on unseen materials by 18\% on XANES and 8\% on EXAFS compared with one MLP per metal (Supplementary Note~2). On the 4,244 Ti and Cu sites with both FEFF and VASP XANES, we split the materials into five folds and predicted each fold with models trained on the other four. Further settings are in the Supplementary Notes.

\subsection{Comparison models}

The from-scratch network uses the published architecture and configuration of AI-EXAFS~\cite{heras2026aiexafs}, an absorber-centred graph network with message passing and attention pooling, here applied to the atoms within 9~\AA{} of the absorber. We trained it from random initialization on our sites and splits, once for XANES and once for EXAFS, with the same loss as the MLP. For each region and training size, we tried one or two further hidden layers after its pooling, four settings of learning rate and dropout, and longer training. For EXAFS, we also tried giving it our path input, joined to its pooled summary of the site before one further layer. We compare with the version with the lowest validation error, averaged over three training runs. It has one further layer in both regions, is trained longer for XANES and, for EXAFS with a tenth of the training data, is given the paths. With all training data, the published configuration has 3.1\% higher XANES error and 24.6\% higher EXAFS error than this version. No released AI-EXAFS model checkpoint was found or used. The wACSFs are the weighted atom-centered symmetry functions of XANESNET~\cite{gastegger2018wacsf,rankine2022xanesnet}, with radial and angular terms to 6~\AA, computed for every atom, averaged in the same shells as the features and read by the same MLP in their place, with all other inputs the same. With the wACSFs and with the RDF alone, the MLP also takes the absorbing metal as a one-hot code, eight numbers of which one is 1, because the features and the from-scratch network already carry the metal in their atom types. OmniXAS~\cite{kharel2025omnixas} was reproduced on our sites in its strongest form, a model trained on all metals and fine-tuned to each.

\subsection{Measured standards}

The measured spectra are those of Ti, Fe, Co, Ni and Cu reference standards in the XAFS database of the Materials Data Repository~\cite{ishii2021mdrxafs,ishii2023integration}. XANES scans were normalized by their edge step, and EXAFS scans were reduced to $\chi(k)$ with Larch~\cite{newville2013larch}. We kept the 63 standards whose structures are absent from training. Each prediction was calibrated to the measured spectrum with a few bounded parameters, an amplitude, an edge shift and a damping factor for EXAFS, and an amplitude, an energy shift, a broadening and a linear background for XANES. These were fitted on the same element's other standards and applied unchanged to the standard in question. The reference is the mean measured spectrum of the element's other standards, and FEFF on each standard's structure is the calculated comparison. Errors are averaged over the standards of each element and then over elements.

\subsection{Errors and statistics}

The error of a site is $\varepsilon = \sum_i (y_i - \hat{y}_i)^2 / \sum_i y_i^2$ over the points of the spectrum, and a model's test error is the mean of $\varepsilon$ over test sites. The relative error of model $X$ against model $Y$ is $\bar{\varepsilon}_X / \bar{\varepsilon}_Y - 1$, negative when $X$ is better, with 95\% bootstrap intervals from 10,000 resamples of test materials. For the comparisons with the from-scratch network, the RDF alone, the wACSFs and untrained weights, and with and without the paths, we also compared each of the three single trained models on one side with each of the three on the other, separately for each draw of untrained weights. With the RDF on XANES and the RDF and the paths on EXAFS, each single trained MLP on the pretrained features beats each single from-scratch network, for every potential, region and training size. Before each set of runs, we fixed the comparisons, and we report every difference by its estimate and interval. The error at each wavenumber (Figs.~\ref{fig:exafs}b and \ref{fig:pretraining}d) sums the squared differences of all test sites in a window 1~\AA$^{-1}$ wide and divides them by the summed squared FEFF signal there, so sites with a stronger signal weigh more. In the refinement example, the targets are FEFF spectra of hematite distorted by known amounts, and the recovered distortion is that of the candidate structure whose predicted spectrum has the smallest error against the target (Supplementary Note~7). Supplementary Notes~3, 5 and 6 give the errors for each metal, compare pretrained and untrained weights against the RDF alone, and examine the test sites predicted worst. Structures are drawn with Pretty Crystal (\url{https://github.com/xyin-anl/pretty-crystal}). 

\section*{Data availability}
The FEFF9 and VASP XANES of the sites are from the OmniXAS release, available at \url{https://doi.org/10.5281/zenodo.14145457}, and the structures from the inputs of those calculations, available at \url{https://doi.org/10.24435/materialscloud:85-8x}. The measured spectra of the reference standards are from the XAFS database of the Materials Data Repository, available at \url{https://doi.org/10.48505/nims.1447}. The FEFF10 EXAFS spectra simulated for this study, figure source data, numerical benchmarks, and exact analysis configurations accompany the code release.

\section*{Code availability}
The implementation and analysis scripts (XASpector) are available at \url{https://github.com/AdvancedPhotonSource/XASpector}. 

\section*{Acknowledgements}
This research used resources of the Advanced Photon Source, a U.S.~Department of Energy (DOE) Office of Science user facility at Argonne National Laboratory, and is based on research supported by the U.S. DOE Office of Science-Basic Energy Sciences, under Contract No.~DE-AC02-06CH11357.

\section*{Author contributions}
All authors conceived the study. X.Y. designed and implemented the methods, ran the calculations and analyses, made the figures and wrote the manuscript. S.K. suggested the multiple-scattering path inputs and the structure-refinement demonstration, and reviewed and edited the manuscript. N.A. proposed the structure-refinement test with a known answer and reviewed and edited the manuscript. J.H. suggested testing the models on measured spectra, and reviewed and edited the manuscript. M.C. supervised the project and edited the manuscript. All authors reviewed the final manuscript.

\section*{Competing interests}
The authors declare no competing interests.

\bibliographystyle{naturemag}
\bibliography{references}

\end{document}